\documentclass[10pt,twocolumn,letterpaper]{article}
\usepackage[margin=0.69in,columnsep=0.24in]{geometry}
\usepackage{amsmath,amssymb,bm,graphicx,booktabs,array,microtype,xcolor,hyperref}
\usepackage[font=small,labelfont=bf]{caption}
\hypersetup{colorlinks=true,linkcolor=blue!45!black,citecolor=blue!45!black,urlcolor=blue!60!black,pdftitle={Exchange response and dipolar selection of magnetic order in DyAgGe},pdfauthor={Feng Zhang, Shiya Chen, Yang Sun, Cai-Zhuang Wang, Vladimir Antropov}}
\newcommand{\e}{\mathbf e}
\newcommand{\q}{\mathbf q}
\newcommand{\R}{\mathbf R}
\newcommand{\uvec}{\mathbf u}
\newcommand{\mub}{\mu_{\rm B}}
\newcommand{\ueV}{\mu\mathrm{eV}}
\newcommand{\Tr}{\operatorname{Tr}}
\newcommand{\diag}{\operatorname{diag}}

\begin{document}
\raggedbottom
\twocolumn[{
\centering\LARGE\bfseries Exchange response and dipolar selection\protect\\ of magnetic order in DyAgGe\par
\vspace{0.7em}
{\normalfont\normalsize Feng Zhang\textsuperscript{1,2}, Shiya Chen\textsuperscript{3}, Yang Sun\textsuperscript{3},
Cai-Zhuang Wang\textsuperscript{1,2}, and Vladimir Antropov\textsuperscript{1,2}\par}
\vspace{0.35em}
{\normalfont\small\itshape
\textsuperscript{1}Ames National Laboratory, Ames, Iowa 50011, USA\par
\textsuperscript{2}Department of Physics and Astronomy, Iowa State University, Ames, Iowa 50011, USA\par
\textsuperscript{3}Department of Physics, Xiamen University, Xiamen 361005, China\par}
}\vspace{0.8em}
\begin{minipage}{\textwidth}
\small
\textbf{Abstract.}
Exchange mediated by valence electrons competes with dipolar interactions in DyAgGe, a proposed Potts spin ice with strong local anisotropy. We present, to our knowledge, the first inverse-susceptibility exchange calculation for this material, using a projected valence response with a frozen magnetic Dy $4f$ core. Our Wannier implementation of rotational perturbation theory compares four static responses on the same Hamiltonian to separate the effects of nonlocal field rotations, site-moment constraints, and a separable rigid-shape response kernel. After Ag and Ge elimination, inverse susceptibility changes the in-plane Dy--Dy exchange hierarchy and reverses the vertical coupling from ferromagnetic to antiferromagnetic relative to spin-polarized RKKY. In the three-dimensional four-direction model, dipoles can favor repeated layers despite antiferromagnetic interlayer exchange. Allowing independent periods for the in-plane and axial components gives a lower-energy constrained rigid-spin candidate. A separate spin-polarized RKKY calculation finds valence spin--orbit exchange small compared with isotropic exchange. Its leading Dzyaloshinskii--Moriya term distinguishes in-plane patterns but cancels for the selected stacking comparison by mirror symmetry. Inverse-susceptibility exchange most closely resembles the earlier OpenMX RKKY in-plane ratios, while constrained rigid-spin exchange gives more favorable comparisons with the dominant experimental modulation and absolute field scales.
\end{minipage}\vspace{1.5em}]

\section{Introduction}

The observed magnetic modulation in DyAgGe has a nonzero in-plane wavevector and repeats along the crystallographic $c$ direction. Neutron diffraction identified square-modulated order with $\q=(1/3,1/3,0)$, and resonant x-ray scattering subsequently detected a zero-field reflection consistent with that wavevector at 4.5~K \cite{baran1998,furuhashi2025}. Thus $q_z=0$ is an experimental constraint on stacking. It does not require the exchange between different Dy layers to vanish, and it does not describe a spatially uniform magnetic configuration.

DyAgGe crystallizes in the noncentrosymmetric hexagonal space group $P\overline62m$, with three Dy atoms in a distorted kagome layer per primitive cell \cite{gibson1996}. Its single-crystal thermodynamics shows transitions near 14.5 and 12~K, together with strongly directional susceptibility and several field-induced transitions \cite{morosan2004}. The local anisotropy restricts the moment directions, whereas exchange and magnetic dipoles determine their relative arrangement. These interactions enter differently: the anisotropy acts on one Dy ion, exchange is mediated by the electronic states, and the dipole energy depends on the full magnetic moment and the three-dimensional geometry.

Schwertfeger \emph{et al.}\ recently proposed a four-state description of DyAgGe and discussed its relation to Potts spin ice \cite{schwertfeger2026}. Their model retains two signs for each moment, one for its in-plane component and one for its component along $c$. They calculated exchange within a single layer, included dipoles, and compared reduced-configuration-space searches and low-temperature simulations with normalized magnetization curves. The separation into two Ising sectors, including the single-layer Dzyaloshinskii--Moriya (DM) contribution, is already part of that construction. The question addressed here is how the selection changes when the electronic response and the interactions between layers are retained explicitly.

Rotating a prescribed exchange field changes the electron spin density, but that density need not rotate through the imposed angle. The exchange curvature therefore depends on whether the field direction or the integrated moment direction is specified. A constraining field can impose the required moment rotation. An alternative starts from the inverse interacting susceptibility, with an explicit approximation for the exchange-correlation response. These responses can differ for small induced moments and for an exchange field with matrix elements between atomic orbital subspaces \cite{Wang1982,Liechtenstein1984,Bruno2003,Antropov2003,Antropov2026RPT}. In a frustrated material, changes in several individually moderate bonds can alter the order of competing configurations.

Inverse-susceptibility exchange and the distinction between field and moment rotations were developed earlier and applied to metallic ferromagnets and Heusler alloys \cite{Antropov2003,Kurtulus2005,Antropov2006}. Reference~\cite{schwertfeger2026} also calculates spin-polarized RKKY exchange parameters, using OpenMX. It uses the same exchange formalism as our spin-polarized RKKY benchmark, implemented in a different code. To our knowledge, the present work gives the first inverse-susceptibility exchange parameters for DyAgGe.

We develop a Wannier response calculation that evaluates local and nonlocal field rotations, site-constraining fields, and an inverse interacting response with a separable rigid-shape kernel in the same atomic-orbital partition. This implementation uses the nonlocal rotation vertices and contact terms of rotational perturbation theory. Comparing the four constructions on one Hamiltonian separates changes due to these vertices and contacts from those due to the moment constraint and response closure. Ag and Ge are eliminated at each wavevector, and the ligand curvature determines whether that operation minimizes the energy. The resulting Dy--Dy couplings are tested in the same local-moment model against the earlier exchange ratios, the measured modulation, and the absolute magnetization and field scales. We also evaluate how valence SOC changes the energies of the in-plane patterns and the layer sequences.

\section{Electronic response and magnetic model}
\subsection{Electronic structure and what is rotated}

The calculation uses $a=7.1067$~\AA\ and $c=4.1973$~\AA, the crystallographic lattice parameters reported by Gibson \emph{et al.}\ \cite{gibson1996}. The Dy fractional coordinate is $x_{\rm Dy}=0.5832333$. The PBE reference has parallel Dy core spins and antiparallel induced Ag and Ge valence moments. The Dy $4f^9$ shell is frozen in a magnetic core. The Wannier subspace contains Dy $6s,5d$, Ag $5s,4d$, and Ge $4s,4p$ orbitals: 48 orbitals per spin and 54 electrons per primitive cell. Localized Wannier functions interpolate the bands, and L\"owdin-orthonormalized atomic projections define the site subspaces. The exchange response uses a $12\times12\times20$ mesh and an electronic smearing of 25~meV. Numerical checks and the remaining projection limitations are given in the Supplement.

Write the collinear Hamiltonian as
\begin{equation}
 H_0=\overline H\otimes1-B\otimes\sigma_z,
 \qquad B=\frac{H^\downarrow-H^\uparrow}{2}.
 \label{eq:h0}
\end{equation}
The matrix $B$ contains the exchange field produced by the magnetic core as well as the valence polarization. The Wannier spin populations are approximately $+0.129\mub$ on Dy, $-0.0125\mub$ on Ag, and $-0.0481$ or $-0.0744\mub$ on the two Ge sites. These are valence spin moments, not the total Dy moments used in the dipole and Zeeman terms.

Rotating a Dy field in Eq.~\eqref{eq:h0} also rotates its assigned core-generated component, while the response variables remain valence spin populations. A separately identified $4f$ source is not rotated with all Dy-valence degrees of freedom free to relax. The couplings therefore describe rotations of the valence moments and the assigned full exchange field. Applying them to localized Dy directions approximates the $4f$--$4f$ interaction; it does not calculate that interaction with independent valence relaxation.

\subsection{Four static exchange constructions}

Let $P_i$ project onto atom $i$, $M_i$ be its signed valence spin population, and $\mathsf M=\diag(M_i)$. All response matrices below refer to the same wavevector and one transverse component. The independent-electron site-spin response is $X_0$; $C$ is the site-spin response to a prescribed exchange-field rotation; and $K$ is the response with two exchange-field vertices. Their signs and normalization are fixed by a common Green-function calculation. No assumption about a spin-wave frequency enters these static quantities \cite{Antropov2026RPT}.

The local-vertex spin-polarized RKKY benchmark uses $P_iB(0)P_i$ as the rotation field and completes its onsite curvature by the nonrelativistic uniform-rotation sum rule \cite{Wang1982,Liechtenstein1984}. Its Green functions retain the full exchange-split reference Hamiltonian, including the nonlocal parts of $B$; no weak-splitting or free-electron approximation is made. A second construction rotates the full nonlocal field with site-dependent spin rotations. Its first derivative contains $\beta_i=\{P_i,B\}/2$, and its second derivative gives the contact matrix $W$. The prescribed-field curvature is
\begin{equation}
 H^B=W-K.
 \label{eq:hb}
\end{equation}
For a nonlocal $B$, the contact matrix also has intersite elements. Equation~\eqref{eq:hb} follows from rotational perturbation theory for the chosen rotation of the electronic Hamiltonian \cite{Antropov2026RPT}. It is not identified with a constrained moment curvature by a force-theorem argument.

The field rotation induces a moment $C\boldsymbol\theta$, whereas a rigid rotation of the reference moment requires $\mathsf M\boldsymbol\theta$. Eliminating the transverse field that supplies their difference gives the constrained rigid-spin approximation (RSA) used here,
\begin{equation}
 H_{\rm RSA}=H^B+(\mathsf M-C)^\dagger X_0^{-1}(\mathsf M-C).
 \label{eq:rsa}
\end{equation}
This constraining-field correction follows Bruno's treatment \cite{Bruno2003}, applied here to the specified nonlocal vertices and contacts. The constraint fixes the rotation of each integrated site moment. It does not require every orbital contribution on that atom to rotate through the same angle.

For the inverse-susceptibility construction \cite{Antropov2003,Solovyev2021}, a separable rigid-shape kernel closes the valence response. Define $\mathsf C_0=\diag(c_i)$ with $c_i=\Tr(\beta_i m)$, where $m$ is the reference spin-density matrix. With $A=X_0^{-1}$ and $T=\mathsf C_0-K+C^\dagger AC$, the calculation uses
\begin{align}
 X^{-1}&=A-ACT^{-1}C^\dagger A,\nonumber\\
 H_{1/X}&=\mathsf M X^{-1}\mathsf M.
 \label{eq:1x}
\end{align}
The kernel fixes the allowed field shapes; it is not the full spatial density-functional kernel. Inverting the interacting response gives the field required to produce a specified pattern of transverse moments and therefore its static energy curvature. This is a matrix inverse over the retained response variables at each wavevector, not a reciprocal of individual real-space couplings. Equations~\eqref{eq:rsa} and \eqref{eq:1x} describe distinct projected response approximations even though both satisfy the uniform-rotation identity. Their detailed definitions and an exact relation between the two implemented matrices are given in the Supplement.

For the quadratic energy $\delta^2E=\boldsymbol\theta^\dagger H\boldsymbol\theta/2$, the offsite unit-vector coupling is $J_{ij}=-s_i s_jH_{ij}$, with $s_i=\operatorname{sign}M_i$. Each physical pair is counted once:
\begin{equation}
 E_{\rm ex}=-\sum_{\langle ij\rangle}J_{ij}\e_i\cdot\e_j.
 \label{eq:exchange}
\end{equation}
Positive $J$ favors parallel moments. The signed moments are essential when Ag or Ge is present. The coefficients in Eq.~\eqref{eq:exchange} already have energy units for unit directions and must not be multiplied by the squared total Dy moment.

Ag and Ge variables are eliminated at each sampled wavevector by the ligand reduction \cite{Solovyev2021}
\begin{equation}
 H_{\rm Dy}^{\rm eff}=H_{DD}-H_{DL}H_{LL}^{-1}H_{LD},
 \label{eq:schur}
\end{equation}
where $D$ and $L$ denote Dy and ligand subspaces. This minimizes the quadratic energy over ligand rotations only if $H_{LL}$ is positive. An indefinite or negative block instead gives a stationary reduction. This distinction is checked explicitly below.

\subsection{Local directions, dipoles, and finite configurations}

We retain the four local directions introduced in Ref.~\cite{schwertfeger2026},
\begin{equation}
 \e_i=\sin\theta\,\sigma_i\uvec_i+\cos\theta\,\tau_i\hat{\mathbf z},
 \qquad \sigma_i,\tau_i=\pm1,
 \label{eq:fourstates}
\end{equation}
with $\theta=55^\circ$ and three in-plane axes $\uvec_i$ related by $120^\circ$ rotations. The tilt is an input from the earlier local-anisotropy calculation. It is not predicted by the present frozen-$4f$ valence SOC model. The local $4f$ anisotropy fixes the allowed directions and contributes no separate pair DM term in this model.

For moment magnitude $\mu$, the other classical terms are
\begin{align}
 E_{\rm dip}&=\frac{\mu_0\mu^2}{4\pi}
 \sum_{\langle ij\rangle}
 \frac{\e_i\cdot\e_j-3(\e_i\cdot\hat{\mathbf r}_{ij})(\e_j\cdot\hat{\mathbf r}_{ij})}{r_{ij}^3},
 \label{eq:dip}\\
 E_Z&=-\mu\sum_i\mathbf B\cdot\e_i.
 \label{eq:zeeman}
\end{align}
We use $\mu=10\mub$ and a full three-dimensional Ewald sum with a spherical macroscopic boundary. The zero-field configurations compared below have zero total moment, so the shape term does not split them. The scalar exchange is retained through 12~\AA. This range is a controlled model cutoff, not a demonstrated infinite-range limit.

The finite-angle model assumes that the bilinear coefficients extracted about the collinear reference apply between the four directions in Eq.~\eqref{eq:fourstates}. An infinitesimal response calculation does not test this transfer. We enumerate independent Ising sectors when mirror symmetry permits, and use larger-cell annealing and seeded comparisons otherwise. Enumeration is exact only within the stated finite configuration spaces and does not establish the unrestricted bulk ground state.

\section{Exchange ratios and the role of induced moments}

\begin{figure*}[t]
 \centering\includegraphics[width=0.94\textwidth]{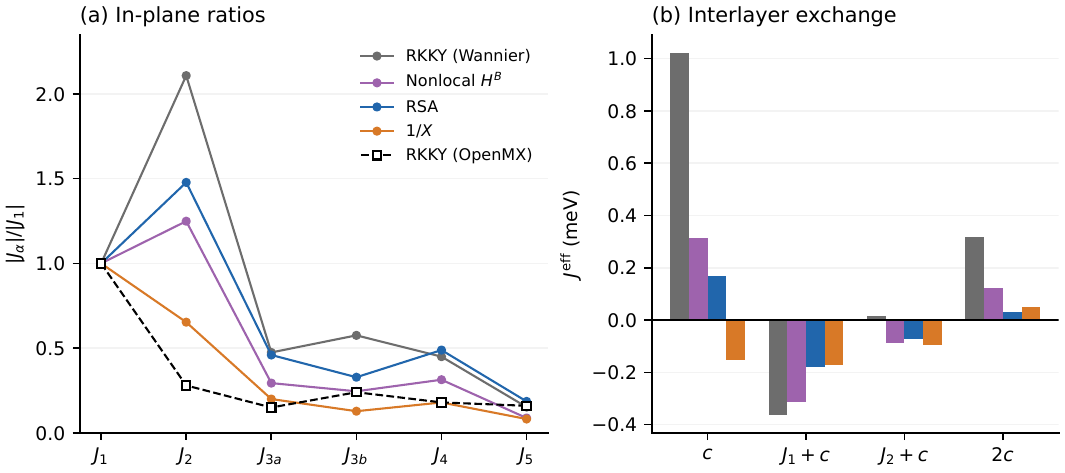}
 \caption{(a) Effective in-plane exchange ratios after Ag/Ge elimination, compared with the single-layer spin-polarized RKKY calculation of Ref.~\cite{schwertfeger2026} in OpenMX. The Wannier and OpenMX RKKY curves use the same exchange formalism with different electronic-structure inputs. All six displayed couplings are antiferromagnetic. $J_{3a}$ has four neighbors per Dy and $J_{3b}$ has two; the latter bond lies along the local twofold axis. (b) Selected interlayer couplings in the pair-once convention. The labels $J_1+c$ and $J_2+c$ specify oblique bonds obtained by translating the corresponding in-plane neighbor by one layer spacing. Their multiplicities are eight and four, respectively; the vertical $c$ and $2c$ bonds each have multiplicity two. The full numerical table is in the Supplement.}
 \label{fig:exchange}
\end{figure*}

All four constructions give antiferromagnetic couplings for the six in-plane classes used in the earlier layer model. The first two neighbors differ most in relative strength. After ligand elimination, $|J_2|/|J_1|$ is 2.108 in spin-polarized RKKY, 1.249 in the nonlocal field rotation, 1.478 in RSA, and 0.653 in $1/X$, compared with 0.28 in the OpenMX RKKY calculation of Ref.~\cite{schwertfeger2026}. Thus $1/X$ is closest to that ratio but still gives a substantially stronger second-neighbor coupling. Its third-neighbor ratios are 0.200 for $J_{3a}$ and 0.128 for $J_{3b}$, compared with 0.15 and 0.24. Interchanging these two equal-distance classes would overstate the agreement.

The root-mean-square deviation of the five ratios other than $J_1$ is 0.179 for $1/X$, 0.443 for nonlocal $H^B$, 0.572 for RSA, and 0.852 for spin-polarized RKKY. These deviations measure agreement with an independent spin-polarized RKKY calculation in OpenMX. The exchange formalism is shared by our RKKY benchmark, but the electronic-structure models differ: Ref.~\cite{schwertfeger2026} includes explicit Dy $4f$ states with $U-J=8$~eV, whereas the present model freezes the $4f$ shell. The reported scale $|J_1|=2.294$~meV also requires confirmation of the extraction and pair-counting convention before an absolute conversion. No exchange set is fitted to it here.

The difference between the two spin-polarized RKKY calculations is substantial and remains unexplained. Our all-site $|J_2|/|J_1|$ is 2.441 before ligand elimination and 2.108 afterward, compared with 0.28 in Ref.~\cite{schwertfeger2026}. Ligand elimination reduces the discrepancy but does not account for it. A uniform energy or pair-counting factor cannot change these ratios. The different $4f$ treatments can change the valence spin splitting and orbital hybridization entering the RKKY response. A comparison with matched electronic Hamiltonians, site projectors, and pair conventions would separate these effects from numerical implementation differences. The closer agreement of our $1/X$ ratios with Ref.~\cite{schwertfeger2026} does not by itself validate the inverse-response approximation.

The small ligand moments have a large effect on several effective bonds. For $1/X$, eliminating Ag and Ge weakens the antiferromagnetic $J_1$ from $-1.285$ to $-0.751$~meV. In spin-polarized RKKY, the same operation strengthens it from $-0.468$ to $-0.577$~meV. Equation~\eqref{eq:schur} depends on the mixed response and the inverse ligand curvature, not simply on the ligand moment magnitude. The opposite changes show that the two constructions assign different orientational energies to the induced polarization.

Reconstructing $H_{LL}$ from the 12~\AA\ real-space tables on all 2880 points of the $12\times12\times20$ grid gives minimum eigenvalues $+0.535$~meV for RSA and $+0.730$~meV for $1/X$. All six ligand eigenvalues are positive at every tested point. In contrast, all six are negative for both prescribed-field constructions throughout that grid; their lowest values are $-2.058$ and $-3.399$~meV. The signs persist at 9 and 10.5~\AA. These signs apply to the finite-range reconstructed matrices with their stated onsite completion; the untruncated density-functional Hessian was not available for this test. In these matrices, the two prescribed-field Schur reductions do not describe relaxation to a local ligand minimum.

The interlayer couplings are comparable with several in-plane terms [Fig.~\ref{fig:exchange}(b)]. The vertical nearest-layer bond is ferromagnetic in spin-polarized RKKY, nonlocal $H^B$, and RSA, but antiferromagnetic in $1/X$. Its effective value changes from $+1.023$ to $-0.152$~meV between spin-polarized RKKY and $1/X$, while $J_1$ remains antiferromagnetic. Together with the reversal of the relative strengths of $J_1$ and $J_2$, this sign change rules out a common rescaling of the RKKY couplings. The $1/X$ oblique $J_1+c$ bond is $-0.172$~meV and has eight neighbors per Dy. Omitting these bonds changes the model even when the selected state repeats along $c$.

For repeated layers, the appropriate reduction is
\begin{equation}
 \widetilde J_{ab}(\R_\parallel)
 =\sum_{R_z}J_{ab}(\R_\parallel,R_z),
 \label{eq:fold}
\end{equation}
which is the $q_z=0$ projection. It is not the restriction $R_z=0$. Purely vertical same-sublattice bonds become constants for this restricted configuration space, while oblique bonds change the in-plane interactions. For example, the folded $1/X$ coefficients associated with the first two in-plane displacements are $-1.131$ and $-0.711$~meV, rather than $-0.751$ and $-0.491$~meV. Their ratio remains near 0.63. Interlayer folding therefore changes the energy scale without removing the strong relative $J_2$.

\section{Magnetic patterns and three-dimensional selection}
\subsection{Competing in-plane configurations}

\begin{figure*}[t]
 \centering\includegraphics[width=0.94\textwidth]{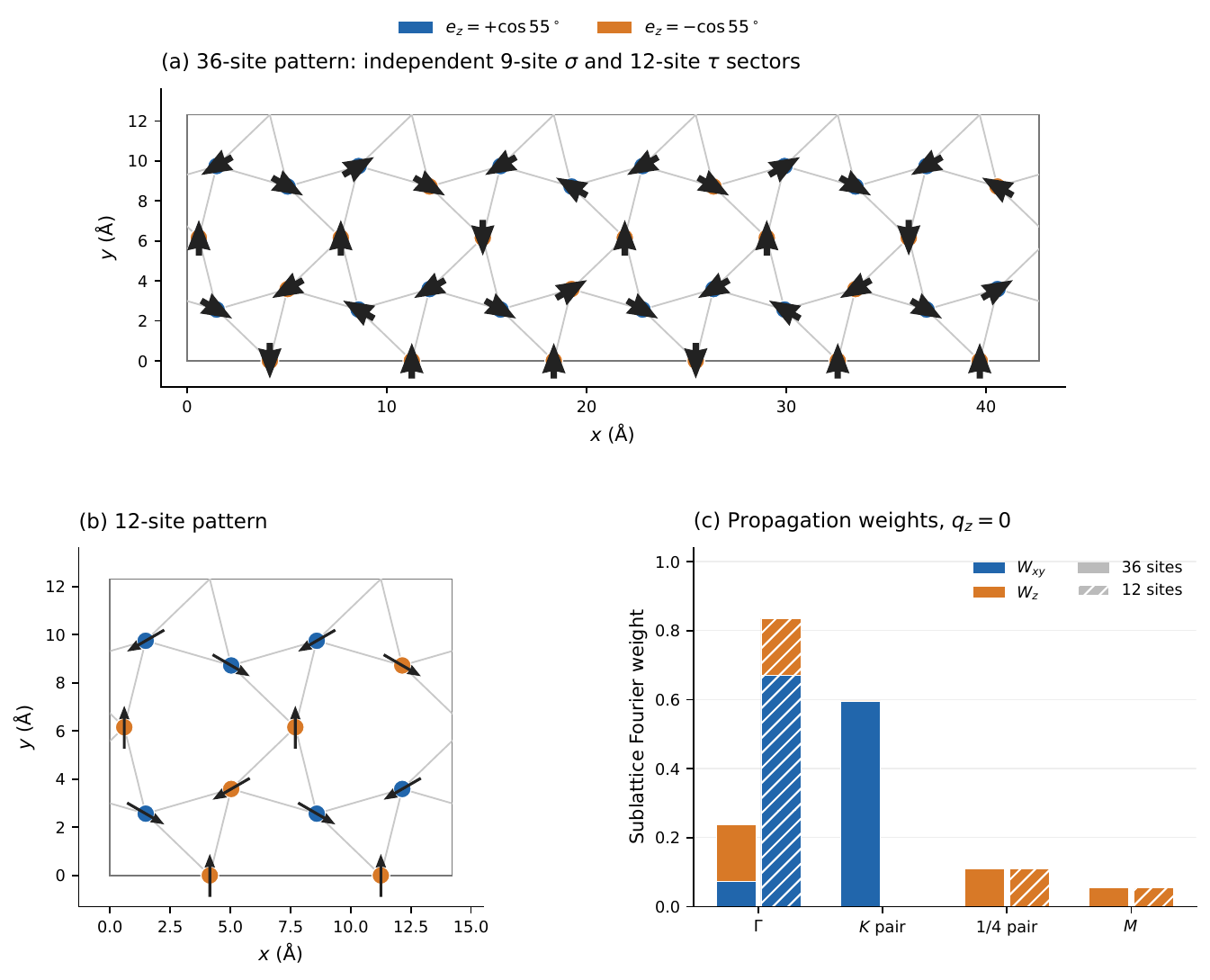}
 \caption{Zero-field configurations with full Ewald dipoles. (a) The 36-site pattern constructed from independently optimal spin-polarized RKKY/RSA sign sectors. (b) The 12-site pattern selected by nonlocal $H^B$ and $1/X$. In (a,b), black arrows show the in-plane directions, and colors distinguish the signs of the $c$ component. The outlines are magnetic cells in symmetry-related domains. (c) Sublattice Fourier weights of the in-plane and out-of-plane components, normalized together to unity. Solid and hatched bars represent the 36- and 12-site configurations, respectively. All displayed vectors have $q_z=0$. Weight at $\Gamma$ can describe an antiferromagnetic basis with no net moment. These weights are not neutron intensities: basis interference, polarization, form factors, and domains must be included for that comparison.}
 \label{fig:patterns}
\end{figure*}

The independent sign sectors need not have the same smallest magnetic cell. Allowing each sector to select its own period produces a 36-site repeated-layer state for spin-polarized RKKY and RSA (Fig.~\ref{fig:patterns}). Its nine-site in-plane pattern combines with a 12-site axial pattern on a common cell, whose full matrix energy has been verified directly. It lies below the earlier 18-site candidate by $13.340~\ueV$/Dy in spin-polarized RKKY and $4.017~\ueV$/Dy in RSA. Restricting both sectors to a common cell of at most 18 sites had excluded this combination. The 12-site configurations remain lowest among the constructed candidates for nonlocal $H^B$ and $1/X$. The 36-site state lowers the variational upper bound on the ground-state energy. The search is not exhaustive over 36-site configurations or the bulk configuration space.

Relative to the 12-site state, the 36-site pattern gains $0.31581$~meV/Dy in dipolar energy. Its exchange cost is $0.18445$~meV/Dy in RSA and $0.58744$~meV/Dy in $1/X$. Dipoles therefore reverse the exchange preference in RSA but are insufficient to do so in $1/X$. The total RSA energies are $-0.86122$ and $-0.72986$~meV/Dy for the 36- and 12-site states; the corresponding $1/X$ values are $-0.55666$ and $-0.82828$~meV/Dy. These numbers compare configurations within each model; different response constructions do not share a common variational functional.

The 36-site configuration has $59.6\%$ of its total squared moment at $\pm(1/3,1/3,0)$, entirely in the in-plane sector. It therefore contains the dominant propagation component observed in diffraction \cite{baran1998,furuhashi2025}. It also has $23.9\%$ of the weight at $\Gamma$ and $16.4\%$ in axial half- and quarter-index components. The latter are not harmonics of a commensurate single-$K$ modulation. These extra components prevent identifying the configuration with a single-$K$ square modulation. The additional satellites and noncollinear basis must be tested against diffraction before assigning this structure to DyAgGe.

The 12-site pattern has equal in-plane signs, giving a $\Gamma$-periodic antiferromagnetic basis because the three $\uvec_i$ sum to zero. The out-of-plane signs produce quarter-period and half-period satellites, up to symmetry-related domains. It does not contain the dominant experimental $K$ modulation in the in-plane sector. The present $1/X$ model thus gives a closer exchange-ratio comparison with the earlier layer calculation while giving a less favorable zero-field propagation-vector comparison with experiment.

\subsection{Why repeated layers can survive antiferromagnetic interlayer exchange}

A negative vertical $J$ alone does not determine the layer sequence. Oblique interlayer bonds connect different sublattices, the local directions have both in-plane and axial components, and the dipole interaction sums over the entire crystal. We compare competing layer arrangements in the same in-plane supercell.

For the selected 24-site $1/X$ cell, the lowest nonrepeated and repeated-layer candidates have the same in-plane signs and differ in their axial signs. With nonrepeated minus repeated as the energy difference, exchange gives $-23.748~\ueV$/Dy and the Ewald dipole term gives $+32.704~\ueV$/Dy at $10\mub$. The remaining $+8.955~\ueV$/Dy selects repeated layers in that cell. The dipolar preference outweighs the exchange preference, leaving a gap several times smaller than either contribution.

For these two fixed sign patterns the dependence on the local angle and dipolar moment is exactly
\begin{align}
 \Delta E(\theta,\mu)=\cos^2\theta\bigg[
 &-0.0721856\nonumber\\[-3pt]
 &+0.0994064\left(\frac{\mu}{10\mub}\right)^2\bigg]
 \quad\text{meV/Dy}.
 \label{eq:crossing}
\end{align}
The mixed terms cancel in this two-layer cell, and the in-plane terms are identical. Both remaining contributions therefore scale as $\cos^2\theta$. The fixed-candidate crossing is at $\mu=8.522\mub$, independent of the angle when $\cos\theta\ne0$. Changing the assumed moment by this amount is a sensitivity test, not an experimental estimate of the ordered moment or a global phase boundary.

\begin{figure*}[t]
 \centering\includegraphics[width=0.94\textwidth]{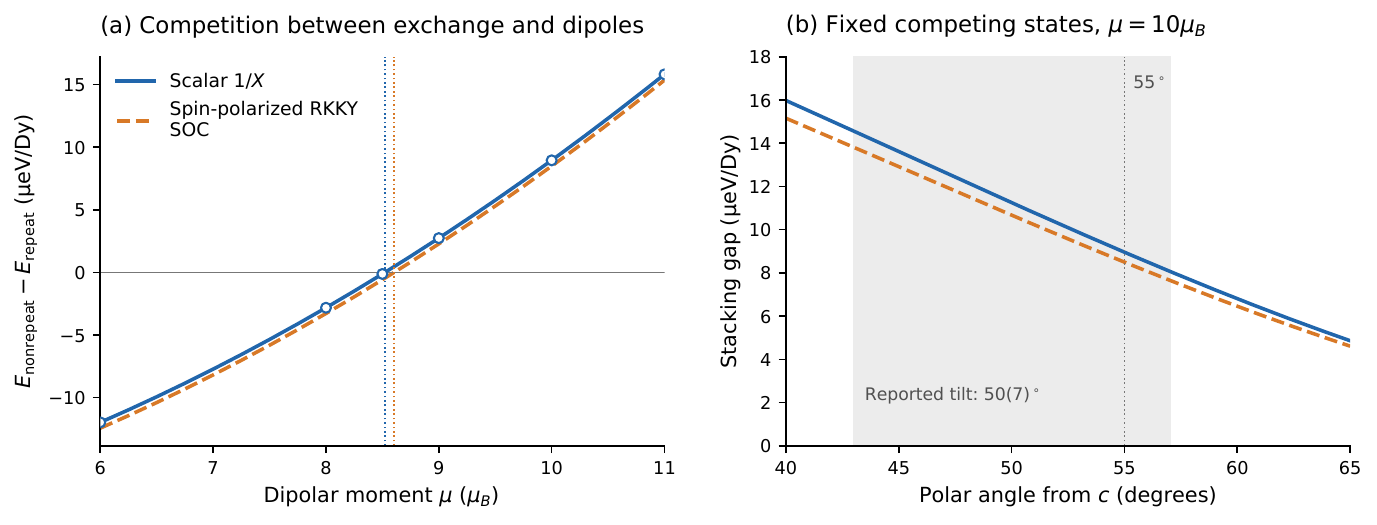}
 \caption{Energy difference between the selected nonrepeated and repeated 24-site $1/X$ candidates. Positive values favor repeated layers. (a) Moment dependence at $\theta=55^\circ$. (b) Angle dependence at $\mu=10\mub$. The curves evaluate fixed sign configurations using 12~\AA\ scalar exchange and full Ewald dipoles. The SOC curve adds the symmetry-projected spin-polarized RKKY Schur tensor correction through 10~\AA\ as a conditional sensitivity test; it is not a relativistic $1/X$ calculation. The shaded angle interval is the $50(7)^\circ$ neutron tilt as quoted in Ref.~\cite{schwertfeger2026}; the local angle is an input here. Exact finite-cell points and the analytic scaling agree to numerical precision.}
 \label{fig:stacking}
\end{figure*}

Earlier searches with different layer periods found no lower nonrepeated state than their repeated-layer candidates. They included exact small-cell sectors and larger annealed cells containing up to 432 Dy sites. In several larger cells a repeated configuration was retained as a seeded upper bound even when random starts did not recover it. The newly constructed 36-site state improves that bound for spin-polarized RKKY and RSA; it has not been subjected to an exhaustive search over new layer sequences. The 24-site gap changes to 8.27 and 13.18~$\ueV$/Dy at scalar cutoffs of 9 and 10.5~\AA, with a different lowest competitor at 9~\AA. These results support repeated layers in the tested models but do not establish an error bar for the bulk stacking energy.

The nonrepeated 24-site competitor has axial Fourier weight at half-integer $l$, including $(0,1/2,1/2)$. Such reflections distinguish stacking from the finite in-plane modulation. The polarization-projected intensity at $(1,1/2,1/2)$ is $2.80\mub^2$ in the stated per-site amplitude normalization, before the Dy form factor and domain average; it vanishes for the repeated state. The presence of this reflection tests the layer sequence; its quoted intensity is not an absolute experimental count rate.

\section{Valence spin--orbit coupling}
\subsection{Tensor scale and local anisotropy}

SOC is added once to the spinor Wannier Hamiltonian,
\begin{equation}
 H(\mathbf n)=\overline H\otimes1-B\otimes\mathbf n\cdot\bm\sigma
 +\sum_a\frac{\xi_a}{2}\mathbf L_a\cdot\bm\sigma,
 \label{eq:socH}
\end{equation}
without updating the scalar potential or exchange field. The atomic constants are 112.36~meV for Dy $5d$, 222.72~meV for Ag $4d$, and 123.33~meV for Ge $4p$. Local prescribed-field vertices give transverse spin-polarized RKKY tensors for reference directions along $x$, $y$, and $z$; a tilted reference tests their assembly. These calculations do not supply relativistic RSA or $1/X$ tensors.

For an oriented physical bond, define
\begin{align}
 E_{ij}={}&-J_{ij}^{\rm iso}\e_i\cdot\e_j
 -\mathbf D_{ij}\cdot(\e_i\times\e_j)
 -\e_i^T\Gamma_{ij}\e_j,\label{eq:tensor}\\
 J_{ij}^{\rm iso}&=\tfrac13\Tr\mathcal J_{ij},\qquad
 D_{ij}^\gamma=\tfrac12\epsilon_{\gamma\alpha\beta}\mathcal J_{ij}^{\alpha\beta},\nonumber\\
 \Gamma_{ij}&=\tfrac12(\mathcal J_{ij}+\mathcal J_{ij}^T)-J_{ij}^{\rm iso}1.\nonumber
\end{align}
Reversing the bond transposes $\mathcal J$ and reverses $\mathbf D$. The horizontal mirror confines $\mathbf D$ to $c$ for an in-plane Dy--Dy bond; vertical bonds can have in-plane DM vectors. These are restrictions on an axial vector \cite{Moriya1960}.

\begin{figure*}[t]
 \centering\includegraphics[width=0.96\textwidth]{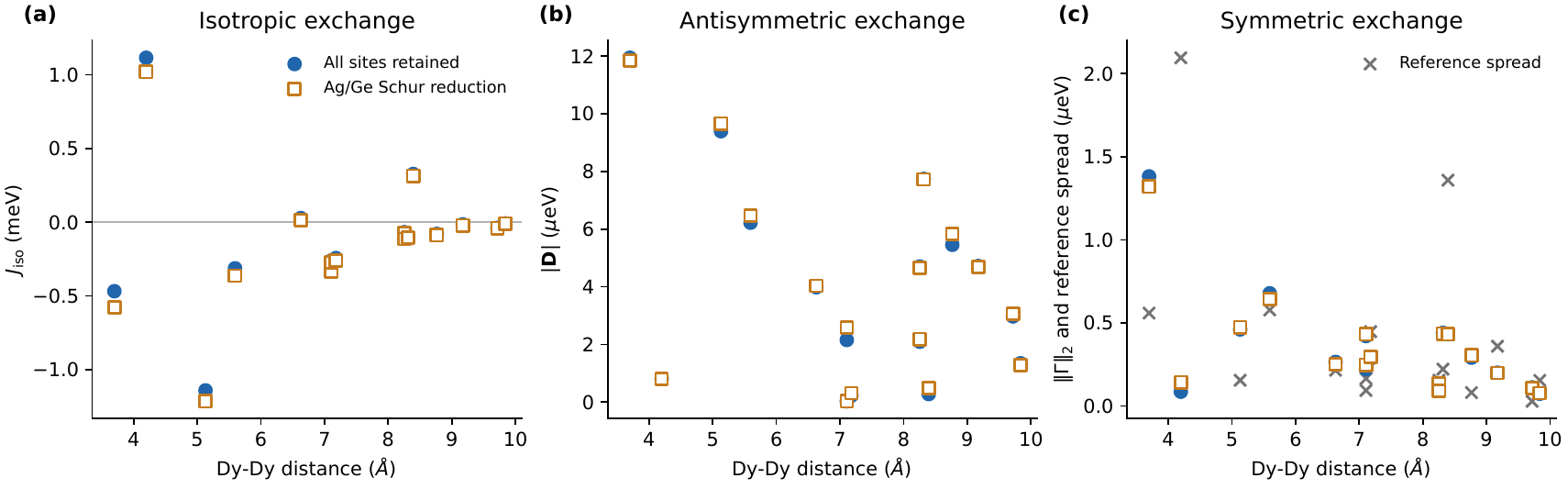}
 \caption{Valence spin-polarized RKKY Dy--Dy tensors through 10~\AA. Filled symbols retain all atomic response variables; open symbols use the supplied Ag/Ge Schur reduction. The panels show isotropic exchange, DM magnitude, and the largest absolute eigenvalue of the symmetric traceless tensor. Crosses show the disagreement of duplicate diagonal components obtained from different reference directions. The nearest-bond DM ratio is 2.55\% before and 2.05\% after elimination; the relative DM scale depends on the bond. The reference dependence is comparable with the largest symmetric anisotropy, so the latter is an order-of-magnitude estimate. The effective SOC values are conditional on their onsite completion.}
 \label{fig:soc}
\end{figure*}

For the nearest in-plane bond, retaining all sites gives $J^{\rm iso}=-0.4681$~meV and $|D|=11.94~\ueV$, or 2.55\% of $|J|$. The second in-plane bond has $J^{\rm iso}=-1.1416$~meV and $|D|=9.40~\ueV$, or 0.82\%. The vertical bond has an in-plane DM magnitude of about $0.81~\ueV$. The largest resolved DM terms are small compared with the dominant isotropic bonds, and their ratio varies between bonds. The largest symmetric eigenvalue is about $1.4~\ueV$, and SOC changes an isotropic Dy--Dy bond by at most about $2.8~\ueV$.

Halving the atomic SOC produces ratios 0.495 for the selected DM amplitude and 0.2496 for the selected symmetric anisotropy, consistent with their leading linear and quadratic orders in SOC. However, the duplicate diagonal tensor components vary by up to $2.1~\ueV$ between reference directions, comparable with $\Gamma$ itself. The tilted-reference fit residual reaches $0.39~\ueV$. These tests resolve the leading DM scale within this model more clearly than the second-order symmetric tensor. They do not establish reference-independent anisotropic exchange for arbitrary magnetic configurations.

The uniform valence electronic free energy at the 25~meV smearing favors $c$ by approximately $27~\ueV$ per primitive cell. This includes SOC on all three species and excludes the local $4f$ anisotropy. It cannot be appended to Eq.~\eqref{eq:tensor} as an independently determined onsite anisotropy without separating its pair contribution. A uniaxial onsite term is constant for the fixed $\theta$ in Eq.~\eqref{eq:fourstates}; it cannot distinguish the sign patterns studied here.

The Ag/Ge elimination for the effective SOC tensors uses onsite blocks completed by a nonrelativistic zero-wavevector row sum. With SOC, a uniform rotation has a physical anisotropy curvature, so this completion does not determine the actual onsite term. Changing that term also changes the inverse ligand block in Eq.~\eqref{eq:schur}. The effective tensors therefore depend on this choice of onsite completion. Their small DM change upon elimination does not identify the microscopic SOC source: the uneliminated Dy--Dy response already propagates through Ag and Ge orbitals. Species-selective SOC calculations would be required for that attribution.

\subsection{In-plane selection and stacking respond differently}

The constrained moments can be noncollinear even without valence SOC. Their bond chirality is
\begin{align}
 \e_i\times\e_j={}&s_\theta^2\sigma_i\sigma_j(\uvec_i\times\uvec_j)\nonumber\\
 &+s_\theta c_\theta\sigma_i\tau_j(\uvec_i\times\hat{\mathbf z})\nonumber\\
 &+s_\theta c_\theta\tau_i\sigma_j(\hat{\mathbf z}\times\uvec_j),
 \label{eq:cross}
\end{align}
where $s_\theta=\sin\theta$ and $c_\theta=\cos\theta$.
There is no $\tau_i\tau_j$ contribution to this cross product. Consequently $D_z$ acts within the in-plane sign sector, while $D_x$ and $D_y$ enter mixed sectors. The same distinction applies to the mixed symmetric components $\Gamma_{xz}$ and $\Gamma_{yz}$.

Reflection through a Dy layer reverses the mixed coefficients for bonds at $R_z$ and $-R_z$. Writing the layer displacement as $R_z=nc$, their Fourier sums contain $\sin(q_znc)$, which vanishes at $q_z=0$ and $\pi/c$. Hence the two Ising sectors separate for configurations with one- or two-layer periodicity, including the three-dimensional bilinear SOC and dipole interactions. They need not separate at a general $q_z$. This extends the single-layer reduction of Ref.~\cite{schwertfeger2026}: bilinear interlayer tensor terms can couple the sectors when the stacking period permits a nonzero mirror-odd contribution.

We apply all crystal operations to remove the small symmetry residuals of the calculated Dy tensors before evaluating the fixed configurations. The largest Cartesian change is $0.22~\ueV$ for the uneliminated Dy block and $0.27~\ueV$ for the effective block. Using the latter, the 36-site pattern has DM energy $-20.701~\ueV$/Dy, whereas the repeated 12-site pattern has $+6.705~\ueV$/Dy. The DM interaction thus favors the former by $27.406~\ueV$/Dy. This effect is first order in SOC because the configurations already have different nonzero bond chiralities. The $D^2/J$ energy scale for induced canting does not describe this first-order splitting of already noncollinear configurations.

Including $\Gamma$ and the isotropic SOC change gives a net preference for the 36-site pattern of $18.176~\ueV$/Dy. On the consistent spin-polarized RKKY baseline, its separation from the 12-site state increases from 0.16969 to 0.18787~meV/Dy. Its fixed-state total is $-2.51951$~meV/Dy. The correction also preserves its advantage over the earlier 18-site candidate. Exact SOC enumeration was performed in the earlier 18- and 24-site test cells; the new 36-site result is a fixed-configuration evaluation.

The stacking competitors in Eq.~\eqref{eq:crossing} share the same $\sigma$ pattern. Their DM energies are identical after symmetry projection, even though both contain a finite contribution from oblique interlayer $D_z$. The difference of all SOC corrections is only $-0.460~\ueV$/Dy, arising from $\Gamma$ and the change of isotropic exchange. Adding that spin-polarized RKKY correction to the scalar $1/X$ model gives a conditional gap of $8.495~\ueV$/Dy and shifts the fixed-candidate moment crossing to $8.604\mub$ [Fig.~\ref{fig:stacking}]. This mixed-method comparison estimates the effect of that tensor correction on the scalar model; it does not provide a relativistic $1/X$ response. The leading DM cancellation follows from the particular configurations and symmetry, rather than from the numerical smallness of $D/J$.

\section{Comparison with experiment and earlier models}
\subsection{Magnetization and absolute scales}

We calculate a zero-temperature $c$-axis field sequence with the full three-dimensional Ewald interaction, restricting the layers to repeat. Each sign sector is enumerated in all 33 in-plane Hermite normal form (HNF) cells with at most 18 Dy sites. The minimum in-plane sector is field independent for $\mathbf B\parallel c$. The lowest axial-sector energy at each magnetization is combined with that in-plane minimum on an explicitly constructed common supercell. The lower envelope of $E_0-BM_c$ gives the field intervals. Every combined configuration on the lower envelope, containing at most 54 Dy sites, was checked with its complete exchange and Ewald matrices. This is an exact enumeration of the specified sector candidates, not an exhaustive search of every 54-site configuration or a test of field-dependent interlayer stability.

\begin{figure*}[t]
 \centering\includegraphics[width=0.95\textwidth]{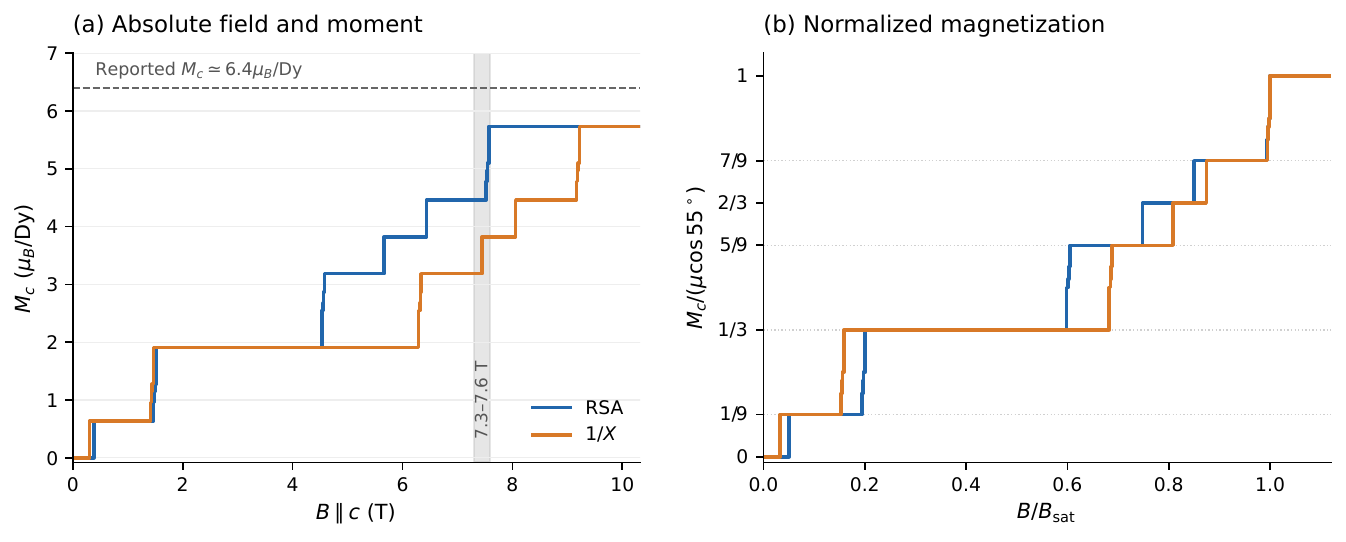}
 \caption{Calculated $c$-axis magnetization in the repeated-layer scalar models with full three-dimensional Ewald dipoles. (a) Absolute moment and field scales for RSA and $1/X$, with $\mu=10\mub$, $\theta=55^\circ$, and a spherical macroscopic boundary. The dashed line marks the reported moment near $6.4\mub$/Dy. The shaded 7.3--7.6~T band spans the field descriptions of the high-field phase in Ref.~\cite{furuhashi2025}; it is not an experimental error bar. (b) The same calculated curves normalized by each model's own limiting moment and saturation field. Dotted lines mark the experimentally reported fractions $1/9$, $1/3$, $5/9$, and $7/9$. The model also has a substantial $2/3$ step. Very narrow additional steps depend on the spherical shape term. No experimental curve has been digitized or fitted. Here saturation means saturation of the $c$ projection; the in-plane sign pattern remains present.}
 \label{fig:field}
\end{figure*}

Furuhashi \emph{et al.}\ report $1/9$, $1/3$, $5/9$, and $7/9$ plateaus for the $c$-axis field at 2~K, with a broad $1/3$ region around 1--4.5~T and a high-field phase near 7.3--7.6~T. The $5/9$ step is particularly evident on increasing field \cite{furuhashi2025}. Both susceptibility-based models contain these fractions, but their absolute field intervals differ (Table~\ref{tab:field}). The RSA $1/3$ plateau spans 1.521--4.531~T and its $c$ projection saturates at 7.573~T. The $1/X$ plateau extends from 1.465 to 6.290~T, with saturation at 9.220~T. Within the fixed parameters and boundary condition, RSA is closer to these measured field scales.

\begin{table}[ht]
 \centering\small
 \caption{Selected field intervals in tesla for the full-Ewald repeated-layer model. The plateau fraction refers to $M_c/(\mu\cos55^\circ)$. The substantial $2/3$ interval has no established counterpart among the reported fractions. The full hull, including narrow shape-dependent steps, is supplied as data.}
 \begin{tabular}{lrr}\toprule
 Fraction or field & RSA & $1/X$\\\midrule
 $1/9$ & 0.385--1.470 & 0.305--1.414\\
 $1/3$ & 1.521--4.531 & 1.465--6.290\\
 $5/9$ & 4.581--5.667 & 6.341--7.450\\
 $2/3$ & 5.667--6.437 & 7.450--8.060\\
 $7/9$ & 6.437--7.522 & 8.060--9.169\\
 $B_{\rm sat}$ & 7.573 & 9.220\\\bottomrule
 \end{tabular}
 \label{tab:field}
\end{table}

RSA predicts an appreciable $2/3$ plateau and places the onset of $7/9$ later than the reported interval around 5.4--7.1~T \cite{furuhashi2025}. The calculation is an equilibrium zero-temperature envelope and cannot reproduce a sweep-dependent metastable step or hysteresis. In addition, the finite-magnetization Ewald energy depends on the macroscopic boundary. Subtracting only the known spherical shape term from the same candidates changes the saturation fields to 7.229 and 8.876~T for RSA and $1/X$. It also collapses several very narrow intermediate fractions. These narrow steps depend on the macroscopic boundary and have not been established as distinct intrinsic phases.

The fixed moment and polar angle also determine the limiting $c$-axis magnetization:
\begin{equation}
 M_c^{\rm max}=10\cos55^\circ\mub=5.736\mub,
 \label{eq:momentlimit}
\end{equation}
about 10\% below the measured high-field projection near $6.4\mub$/Dy \cite{furuhashi2025}. No adjustment of exchange can change Eq.~\eqref{eq:momentlimit} within the restricted local state space. Using $50^\circ$ would give $6.428\mub$, but it also multiplies every critical $c$-axis field of this scalar model by $\cos50^\circ/\cos55^\circ=1.121$. The axial exchange and dipole energies scale as $\cos^2\theta$, while the Zeeman term scales as $\cos\theta$. An angle change that matches the measured moment projection therefore changes the field comparison as well. Finite single-ion anisotropy and field-induced rotation are possible physical corrections; the present hard direction constraint does not test them.

The RSA minimum keeps its $K$-modulated in-plane sector throughout the $c$-axis field scan, including the $1/3$ plateau. In the $1/X$ model, both sectors of that plateau are primitive-cell periodic, with no $K$ component. This favors the RSA pattern class when compared with the observed $K$ reflection in field, but it also exposes a limitation of exact sector separation. At the measured reflection $(2/3,8/3,0)$, the calculated fixed-domain amplitude is identical at zero field and on the $1/3$ plateau, whereas the measured intensity increases toward 2~T \cite{furuhashi2025}. Other plateaus can add an axial $K$ component; the in-plane amplitude itself remains field independent. Thermal fluctuations, domain populations, or rotations outside the fixed local directions would be needed to change it. Above the model's $B_{\rm sat}$ only the axial signs are fully polarized. The calculation does not establish a fully collinear forced-ferromagnetic structure.

The older layer-model comparison gave a close normalized $1/3$ plateau for folded $1/X$ and the published six-shell model: 0.155--0.689 and 0.169--0.699 in units of each saturation field. That earlier calculation used exchange alone or intralayer dipoles, not the present Ewald interaction. Figure~\ref{fig:field} shows why the absolute axes must be retained. Similar fractional steps can coexist with different limiting moments, field scales, and propagation vectors.

\subsection{What the propagation and thermal data constrain}

The dominant experimental $K$ component distinguishes the RSA/spin-polarized RKKY 36-site pattern from the $1/X$ pattern, but the extra satellites and moment basis remain untested. The resonant experiment also observes field evolution of the $K$ peak while leaving the full moment arrangements undetermined \cite{furuhashi2025}. The zero-field matching of one wavevector therefore does not validate an entire field sequence.

Morosan \emph{et al.}\ report transitions at 14.5(1) and 12.15(10)~K, an effective paramagnetic moment near $10.4\mub$, and Curie--Weiss temperatures $\Theta_{ab}=-25.5$~K and $\Theta_c=+7.4$~K \cite{morosan2004}. The effective paramagnetic moment is not the ordered moment in Eq.~\eqref{eq:dip}. The strong directional difference in $\Theta$ also cannot be equated directly with the sign of a single interlayer bond: crystal-field populations and the full anisotropic susceptibility enter that comparison. We have not calculated the thermal transitions, crystal-field level populations, or the finite-temperature susceptibility.

The small stacking energy should not be identified with an ordering temperature by dividing it by $k_{\rm B}$. It is the energy difference between two collective configurations after much larger exchange and dipole terms cancel. Thermal selection depends on excitations, entropy, domain walls, and the interaction range. Similarly, four allowed local directions and competing periodic states do not by themselves establish a Potts spin-ice phase. Such a claim requires the relevant local constraints, their degeneracy or entropy, and correlations over a finite temperature interval.

Furuhashi \emph{et al.}\ also report an anomalous Hall contribution associated with a regime of spin fluctuations \cite{furuhashi2025}. The present calculation does not evaluate that transport response. DM couples to the vector chirality $\e_i\times\e_j$, whereas a scalar spin chirality involves three moments, $\e_i\cdot(\e_j\times\e_k)$. A finite pair DM interaction does not determine the scalar-chirality correlations, electronic Berry response, or fluctuation dynamics. Calculating the Hall response would require those correlations and their coupling to the electronic states.

\subsection{Advantages and limitations of inverse-susceptibility exchange}

A Hamiltonian for moment directions requires the energy cost of rotating those moments. The advantage of $1/X$ is that it obtains this cost from the field needed to impose the selected transverse moment pattern, including the feedback of the specified response kernel. Because the susceptibility couples different sites, rotating one selected moment while keeping the others fixed can require fields on several sites \cite{Antropov2006}. The induced valence moments need not follow a prescribed local field rotation. This distinction matters for DyAgGe because the small Ag and Ge polarizations affect both the magnitude and the sign of effective Dy couplings. In the reconstructed finite-range $1/X$ matrices, their positive transverse block makes elimination a local energy minimum. The positive block in RSA shows that this property is also obtained by the site-constraining-field construction; it is not unique to $1/X$.

Spin-polarized RKKY has a simpler calculation: its exchange bubble needs the local rotation vertices and the spin-polarized Green functions. It already includes the electron spin-density response to those fields. Its limitation here is that the resulting moment rotation is not constrained, and its local vertices omit the nonlocal field derivatives and contact terms. For the nonlocal field rotation, the mismatch between field-induced and imposed moment rotations is measured by $\mathsf M-C$ in Eq.~\eqref{eq:rsa}. The constraining-field correction vanishes when these rotations coincide. A small mismatch can still matter in a weak-response channel because the correction contains $X_0^{-1}$. The changes in the DyAgGe exchange parameters are not uniformly small.

The intermediate calculations show why the full difference from spin-polarized RKKY cannot be assigned to matrix inversion alone. Replacing local vertices by the complete nonlocal field rotation already changes relative bond strengths. RSA then adds the field needed to enforce the site moments, while $1/X$ closes and inverts the response with its specified kernel. All four calculations use the same electronic structure, so these changes arise from the response construction rather than a different band calculation or a fitted exchange scale. They describe different approximations to exchange mediated by the same valence electrons.

The main limitation of the present $1/X$ calculation is the projected kernel. Its allowed field shapes and its treatment of the frozen-core contribution determine the interacting response being inverted. Inverse response can also amplify errors in poorly conditioned projected channels. A positive ligand block does not establish the accuracy of that kernel, the stability of the Dy reference, or the transfer of its infinitesimal curvatures to finite-angle configurations. The computed $1/X$ model has the closest in-plane ratios to the OpenMX RKKY calculation, but its lowest calculated modulation differs from the dominant experimental component. RSA selects the $K$-dominated pattern and gives a closer absolute field scale at the fixed moment and tilt, despite its less similar shell ratios.

Uniform-rotation sum rules do not remove this distinction. In the implemented response space, RSA uses the nonlocal contact $W$, whereas the separable $1/X$ closure uses $\diag(c_i)$. The Supplement derives their matrix difference and the contribution of internal sublattice response to the long-wavelength coefficient. The finite-range stiffness coefficients are negative about the unstable collinear reference and vary with the real-space cutoff. They are static energy curvatures, not observed magnon velocities. Equality of spin-polarized RKKY, RSA, and $1/X$ at small wavevector cannot be inferred from the common zero mode or from agreement on a few short-range bonds.

A response with a separately rotated $4f$ source field would determine how much of the present difference comes from tying the Dy valence polarization to the core rotation. Calculations about the candidate noncollinear structures would test whether the collinear-reference bilinear coefficients are transferable. A relativistic constrained response must retain the physical onsite SOC curvature before ligand elimination. Longer-range and lower-smearing checks should compare competing-state energies directly; the recorded sub-$0.03$~meV changes of individual bonds do not establish a few-$\ueV$/Dy accuracy for their weighted sum. These calculations would test the response approximation and the energy ordering without fitting the exchange scale to a normalized magnetization curve.

\section{Conclusions}

We have presented, to our knowledge, the first inverse-susceptibility exchange calculation for DyAgGe. The Wannier implementation developed here compares four rotational-response constructions using the same Hamiltonian and atomic site partition. It distinguishes the effects of nonlocal field rotation, site-moment constraints, and the specified response kernel. Changing from spin-polarized RKKY to $1/X$ reduces $|J_2/J_1|$ from 2.108 to 0.653 and reverses the vertical interlayer coupling from $+1.023$ to $-0.152$~meV. These changes cannot be reduced to an overall exchange scale. For the tested reconstructed matrices, $1/X$ and RSA allow Ag and Ge to be eliminated at a local minimum of their orientational energy; the prescribed-field constructions give stationary reductions.

The scalar uniform-rotation identities are satisfied to numerical precision, and independent reconstruction of the finite-cell energies checks the consistency of the implementation. Refining the response mesh changes the tested short-range exchange coefficients by at most 0.015~meV. The large response-dependent changes of individual bonds exceed this mesh variation. These checks do not establish a few-$\ueV$/Dy accuracy for the competing-state energy differences, which remain sensitive to the response approximation and interaction range.

Combining independently optimized sign sectors lowers the previous spin-polarized RKKY/RSA repeated-layer energy and gives a 36-site candidate with dominant in-plane $K$ order. The three-dimensional four-direction model also shows how repeated Dy layers can be selected despite appreciable antiferromagnetic interlayer exchange. For a matched $1/X$ pair of stacking candidates, a $32.70~\ueV$/Dy dipolar preference overcomes a $23.75~\ueV$/Dy exchange preference of the opposite sign. The resulting small gap depends on the assumed moment and the response construction. Retaining the interlayer bonds is necessary to obtain this balance.

The valence SOC calculation resolves DM exchange near $12~\ueV$ on the nearest in-plane bond. This interaction distinguishes the calculated in-plane patterns at first order in SOC, but it does not split the selected stacking competitors because their in-plane signs coincide and mirror-odd terms cancel. The symmetric anisotropy depends more strongly on the reference direction, and the effective SOC tensors depend on the imposed onsite completion.

The dominant experimental $(1/3,1/3,0)$ component favors the RSA/spin-polarized RKKY 36-site pattern over the calculated $1/X$ pattern, while the OpenMX RKKY in-plane ratios are closer to $1/X$. A quantitative account must reconcile these two comparisons with ligand stability and the absolute moment and field scales.

The calculations identify competing ordered candidates within the four-direction model proposed for Potts spin ice in DyAgGe. Establishing an ice regime requires finite-temperature correlations and local-constraint statistics. An ordered low-temperature state does not exclude such a regime at intermediate temperatures.

\section*{Acknowledgments}

Work was supported by the U.S. Department of Energy, Office of Basic Energy Sciences, Division of Materials Science and Engineering. Ames National Laboratory is operated for the U.S. Department of Energy by Iowa State University under Contract No. DE-AC02-07CH11358. The work at Xiamen University was supported by the National Natural Science Foundation of China (Grant No. T2422016).

\section*{Data and reproducibility}

The data supporting this study are available in the Supplemental Material.

\end{document}